\documentclass[onecolumn]{aastex701}

\begin{document}

\title{Coronal Loop Heating by Outflow Jets of Magnetic Reconnection Near the Loops' Foot}

\correspondingauthor{Chen Xing}
\email{chenxing@nju.edu.cn}

\author{Jinghang Su}
\affiliation{School of Astronomy and Space Science, Nanjing University, Nanjing 210023, People's Republic of China}
\affiliation{Key Laboratory for Modern Astronomy and Astrophysics (Nanjing University), Ministry of Education, Nanjing 210023, People's Republic of China}
\email{652024260007@smail.nju.edu.cn}  
\author{Chen Xing}
\affiliation{School of Astronomy and Space Science, Nanjing University, Nanjing 210023, People's Republic of China}
\affiliation{Key Laboratory for Modern Astronomy and Astrophysics (Nanjing University), Ministry of Education, Nanjing 210023, People's Republic of China}
\email{chenxing@nju.edu.cn}
\author{Xin Cheng}
\affiliation{School of Astronomy and Space Science, Nanjing University, Nanjing 210023, People's Republic of China}
\affiliation{Key Laboratory for Modern Astronomy and Astrophysics (Nanjing University), Ministry of Education, Nanjing 210023, People's Republic of China}
\email{xincheng@nju.edu.cn}
\author{Mingde Ding}
\affiliation{School of Astronomy and Space Science, Nanjing University, Nanjing 210023, People's Republic of China}
\affiliation{Key Laboratory for Modern Astronomy and Astrophysics (Nanjing University), Ministry of Education, Nanjing 210023, People's Republic of China}
\email{dmd@nju.edu.cn}  

\begin{abstract}
Coronal loops constitute observable manifestations of magnetic flux systems in the solar corona. It has been proposed that they could be heated by magnetic reconnection occurring near their footpoints, yet the details of this process remain poorly understood. Here we investigated a coronal-loop heating event using joint observations from the Solar Dynamics Observatory, the Interface Region Imaging Spectrograph, and the Chinese H$\mathrm{\alpha}$ Solar Explorer. It is found that the heating is closely associated with a blowout jet event that occurred in a fan-spine configuration near the loops' foot. During the jet, magnetic reconnection occurs near the null point of the fan-spine structure, indicated by oppositely directed Doppler velocities. The reconnection injects both hot and cold plasma into the coronal loops around the outer spine, resulting in an increase in temperature and mass density within the loops. The observations provide evidence for the argument that coronal loops are heated via magnetic reconnection near their footpoints, also shedding light on their reconnection configuration and the transport of associated energy and plasma.
\end{abstract}


\section{Introduction}
Coronal loops are bright, arch-shaped structures in the solar corona, observable in the extreme ultraviolet (EUV) and X-ray bands \citep{2011ApJ...734...90W,2018ApJ...857..137G}. They have been extensively studied for decades through theoretical, observational, and numerical approaches, with particular emphasis on the underlying heating process \citep{2014LRSP...11....4R,2014A&A...564A..12C,2015NatPh..11..492C,2024ApJ...973L...1L}. Because coronal loops are widely believed to represent magnetic flux tubes in which plasma is confined and relatively isolated from the surroundings, they provide an ideal laboratory for investigating how energy and plasma are transported into the corona \citep{2014LRSP...11....4R}, which is a crucial aspect of understanding the long-standing coronal heating problem \citep{2006SoPh..234...41K,2019PASJ...71R...1H}. 

It has been established that magnetic reconnection \citep{1983ApJ...264..635P,1983ApJ...264..642P,1988ApJ...330..474P,2015RSPTA.37340256K,2018NatCo...9..692Y,2024NatAs...8..706L} and wave dissipation \citep{1942Natur.150..405A,2005LRSP....2....3N,2020SSRv..216..140V,2019ApJ...870...55G} are two major mechanisms of coronal-loop heating, with turbulent cascades \citep{2018ApJ...854...32Z,2026ApJ..1004..143Z} transferring energy toward small dissipative scales. The framework of magnetic reconnection driving coronal-loop heating can be further divided into two scenarios, depending on the height at which energy is released by the reconnection. Specifically, the magnetic braiding model argues that the magnetic strands within the loops interact with each other as tangled by photospheric motions. This could trigger component reconnection and release energy directly in the corona, appearing as nano-flares in observations \citep{1988ApJ...330..474P,2007ApJ...662L.119S,2013Natur.493..501C,2014ApJ...780..102T}.

The other scenario proposes that the reconnection causing coronal-loop heating occurs in the lower atmosphere \citep{2017ApJS..229....4C}. This scenario is supported by \citet{2019ApJ...887...56T,2022ApJ...929..103T}, who reported field-aligned outflows or intensity propagation from reconnection-related brightenings near the foot of small coronal loops. In addition, it is supported by a series of case studies and statistical studies \citep{2014ApJ...795L..24T,2018A&A...615L...9C,2020A&A...644A.130C}, in which flux cancellation—a signature of magnetic reconnection—is often detected at the footpoints of coronal loops. \citet{2018ApJ...862L..24P,2021A&A...649A.101S,2021A&A...647A..31P} further provide a theoretical description of the magnetic configuration and the location of energy release associated with flux cancellation. However, there is a paucity of observational evidence detailing the magnetic configuration and how energy and mass are transported by reconnection from the feet of coronal loops into loops.

In this study, we investigated a large-scale coronal-loop heating event related to a jet/flare, taking advantage of multi-wavelength space-based observations. The coronal loops correspond to the outer spine of a fan-spine structure connecting the flare source region and a remote polarity. The magnetic reconnection associated with the jet/flare occurred near the null point of the fan-spine structure, close to one foot of loops \citep[e.g.,][]{2023NatCo..14.2107C}. During the flare, plasma was ejected upward and partially heated by the reconnection and was subsequently injected into the coronal loops, leading to the coronal loop heating. These results support the model that the heating of coronal loops is caused by the magnetic reconnection taking place in the vicinity of the coronal loop footpoints. Furthermore, they illustrate the reconnection configuration and the transport of energy and mass in this model, thereby contributing to our understanding of the coronal-loop heating associated with magnetic reconnection on smaller spatial scales or in the lower atmosphere. Section \ref{sect2} describes the dataset and instruments used in this study. Section \ref{sect3} presents the results. A summary followed by discussion is shown in Section \ref{sect4}.

\section{Data and Instruments}
\label{sect2}
The data used in this study were obtained from four instruments. The Atmospheric Imaging Assembly \citep[AIA; ][]{2012SoPh..275...17L} onboard the Solar Dynamics Observatory \citep[SDO; ][]{2012SoPh..275....3P} provides extreme ultraviolet (EUV) images with a pixel size of 0.6 arcsec and a cadence of 12 s. The Helioseismic and Magnetic Imager \citep[HMI; ][]{2012SoPh..275..229S} onboard SDO provides full-disk vector magnetograms at a cadence of 720~s and line-of-sight (LOS) magnetograms at a cadence of 45~s, both with a pixel size of 0.5~arcsec. The Interface Region Imaging Spectrograph \citep[IRIS; ][]{2014SoPh..289.2733D} provides slit-jaw images (SJI) in four passbands ($1330,\ 1400,\ 2796,\ 2832\ \mathrm{\text{\text{\AA}}}$) and spectra in the near-ultraviolet (NUV) and far-ultraviolet (FUV) bands, operating in either raster scan or sit-and-stare mode. The spectral sampling of $\mathrm{Si \ IV \ 1402.77\ \text{\text{\AA}}}$ window is $\mathrm{0.05\ \text{\text{\AA}}}$ per pixel in our observations, corresponding to four-pixel spectral summing in the FUV channel, which enables us to derive Doppler velocities in the region of interest. We also used the data from the $\mathrm{H\alpha}$ Imaging Spectrograph (HIS) onboard the Chinese $\mathrm{H\alpha}$ Solar Explorer \citep[CHASE; ][]{2022SCPMA..6589602L,2022SCPMA..6589603Q}. It provides full-disk $\mathrm{H\alpha}$ spectroscopic images with the spatial and spectral samplings of 1.04 arcsec and $\mathrm{0.048\ \text{\AA}}$ per pixel in binning mode, thus enabling diagnostics of the line-of-sight plasma motions.

\section{Results}
\label{sect3}
\subsection{Event Overview}

\begin{figure*}[ht!]
    \centering
    \resizebox{\hsize}{!}{\includegraphics{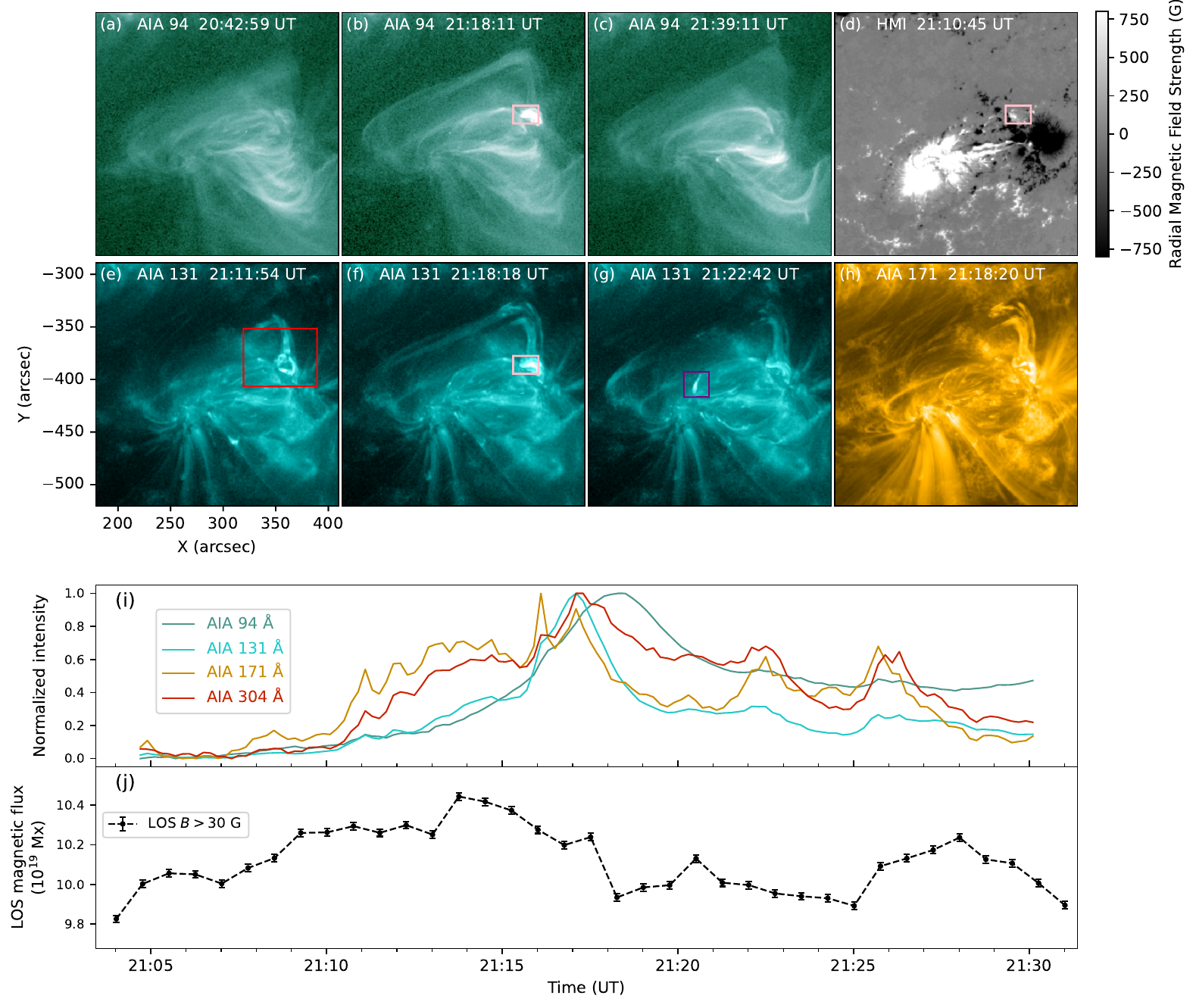}}
    \caption{Overview of the event. (a)-(c) Coronal loops in the AIA 94 $\mathrm{\text{\AA}}$ passband. (d) Distribution of radial magnetic field strength before the flare. (e)-(g) AIA 131 $\mathrm{\text{\AA}}$ images during the coronal-loop heating event. The pink boxes in panels b,d,f mark the source region of the flare/jet and also the region used to calculate the line-of-sight (LOS) magnetic flux shown in panel j. The red box in panel e indicates the field of view of the IRIS observations shown in Fig. \ref{IRIS_fig}. (h) AIA 171 $\mathrm{\text{\AA}}$ image at an intermediate moment of the event. (i) Normalized light curves of the spatially integrated AIA intensities in the 94, 131, 171, 304\ $\mathrm{\text{\AA}}$ channels. Because the coronal loops span a large distance, the intensities were integrated over the entire field of view shown in panels a-h. (j) Temporal evolution of the positive LOS magnetic flux within the region marked by the pink boxes, including only pixels with ${B_\mathrm{LOS}}>30$~G. Error bars indicate uncertainties calculated using standard error propagation, assuming independent per-pixel uncertainties of 7~G. \citep{2016SoPh..291.1887C}. A nine-second movie of AIA 94 and 131 $\mathrm{\text{\AA}}$ images is available online, showing the entire eruption process. The time range shown in panel i corresponds to seconds 4 through 8 in the movie.}
    \label{aia_fig}
\end{figure*}

On 18 June 2024, a C3.5-class flare occurred around 21:17 UT in NOAA active region 13712, located in the southwestern part of the solar disk (Fig. \ref{aia_fig}). During the flare, EUV brightenings first appeared in the source region (Fig. \ref{aia_fig}e). Afterwards, a jet was expelled upwards from the source region and propagated along a bundle of coronal loops (Fig. \ref{aia_fig}b,f) before gradually fading (Fig. \ref{aia_fig}g). As a result, the coronal loops became markedly bright during the flare and remained visible after the flare for several hours in the AIA 94 $\mathrm{\text{\AA}}$ passband (Fig. \ref{aia_fig}b,c). Fig. \ref{aia_fig}i shows the light curves of the flare and associated coronal-loop brightening. Specifically, the EUV emissions began to increase at approximately 21:07 UT and peaked around 21:17 UT, after which they gradually decreased. The two minor peaks around 21:22 UT and 21:26 UT originated from emissions in the purple box in panel g and were not related to the event analyzed here.

As indicated in 131 $\mathrm{\text{\AA}}$ images, the flare seems to occur in a fan-spine structure, with the bright low-lying flare loops roughly marking the dome of the fan-spine configuration and the jet outlining the outer spine (Fig. \ref{aia_fig}f). The fan-spine configuration is also suggested by the distribution of photospheric magnetic fields, which shows that the flare/jet originated from a parasitic positive polarity embedded within the surrounding negative-polarity field (Fig. \ref{aia_fig}d). Furthermore, it is supported by the appearance of brightenings at the remote positive polarity.

\subsection{Evolution of Coronal Loops}
\label{sect3.2}
\begin{figure*}[ht!]
    \centering
    \resizebox{\hsize}{!}{\includegraphics{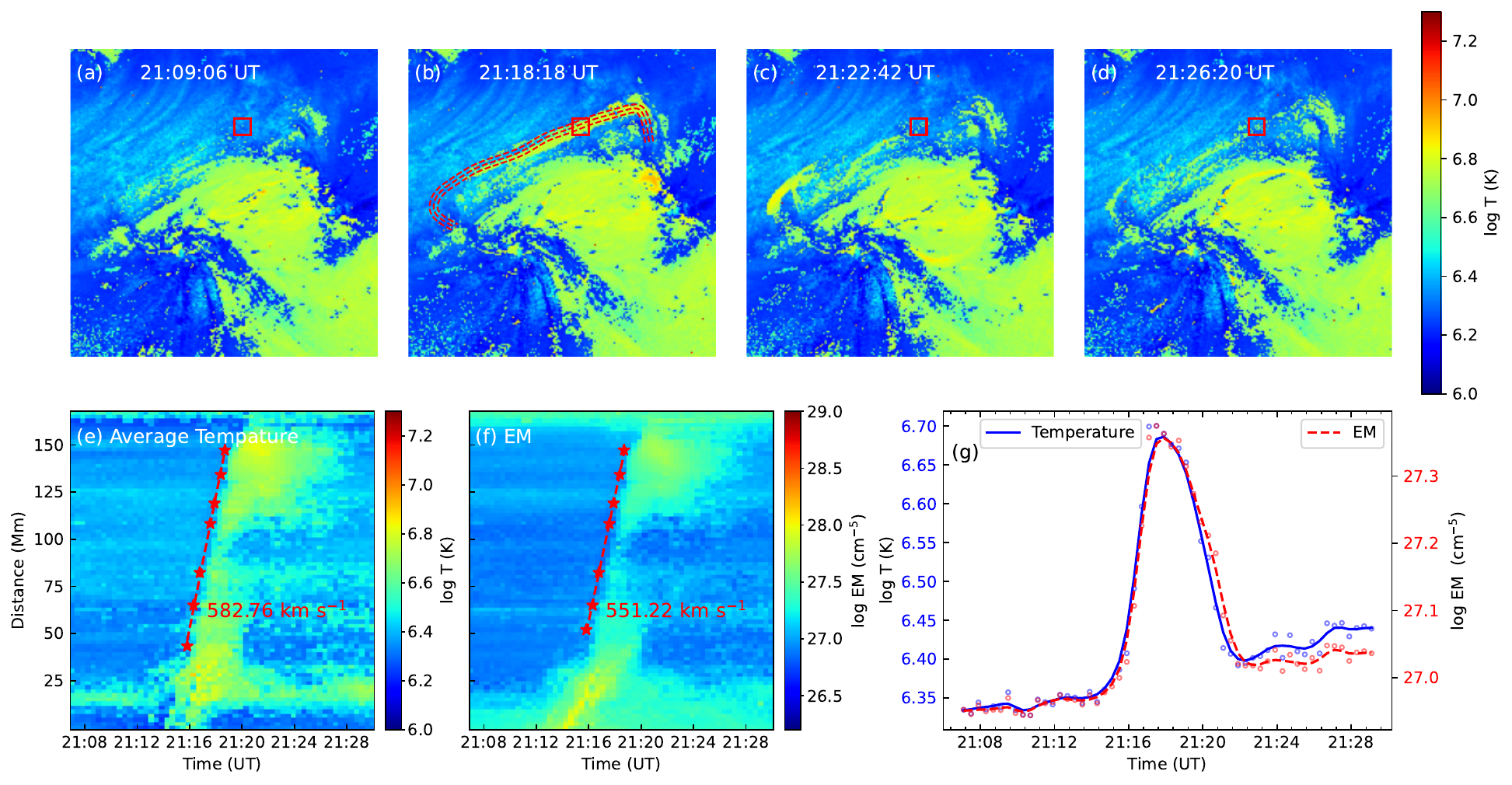}}
    \caption{Temporal evolutions of the DEM-weighted average temperature and EM. (a)-(d) The heating process of the coronal loops revealed by the average temperature evolution. Red boxes in (a)-(d) are the regions where the temporal profiles are derived in panel g. (e), (f) are the time-distance plots sampled from the slits marked as red dash curves in panel b. The slits originate from the base of the fan-spine structure, and the y-axes represent the distances along the slits from their starting points. Panel e depicts the temporal evolution of average temperature along the slits, and panel f shows that of EM. The red stars mark the leading fronts, with values in red showing the propagation speed of plasma obtained from linear fits. (g) The temporal evolutions of the average temperature and EM in the red boxes.}
    \label{DEM_fig}
\end{figure*}

The coronal loops along the outer spine were clearly visible in the high-temperature AIA passbands, i.e., 94 and 131 $\mathrm{\text{\AA}}$ (Fig. \ref{aia_fig}b,e-g), but were absent from lower-temperature passbands such as 171 $\mathrm{\text{\AA}}$ (Fig. \ref{aia_fig}h). This suggests that the flare/jet heated the loops to high temperatures. To analyze the thermodynamic evolution of coronal loops, we applied the differential emission measure (DEM) method \citep{2012ApJ...761...62C} to derive the DEM-weighted average temperature and emission measure (EM). Because different AIA passbands have distinct temperature response functions, plasma at a given temperature contributes differently to each channel. This makes it possible to reconstruct the temperature distribution of coronal loops. The DEM analysis was performed over the same region shown in Fig. \ref{aia_fig}, with a temperature range of $5.7 \leq \log T \leq 7.3$. As shown in Fig. \ref{DEM_fig}a-d, the heated coronal loops were filled with dense and hot plasma at an average temperature of approximately $5\ \mathrm{MK}$, which subsequently propagated along the loops from their right to the left footpoints.

To analyze the motions of hot and dense plasma along the coronal loops in detail, we placed three parallel slits along the loops (Fig. \ref{DEM_fig}b). The time-distance plots were then constructed by averaging the values over these three slits. As shown in the temperature and EM plots, the hot and dense plasma propagated at an approximately constant plane-of-sky speed of $550\ \mathrm{km\ s^{-1}}$ (Fig. \ref{DEM_fig}e,f). The high-temperature front and the high-density front remained aligned during the propagation, taking about five minutes to travel from one footpoint to the other. To further clarify the heating of coronal loops, we derived the temporal evolutions of the average temperature and EM (Fig. \ref{DEM_fig}g) in a red box at the middle section of the loops (Fig. \ref{DEM_fig}a-d). The average temperature and EM curves exhibit highly similar temporal profiles. Most importantly, they clearly show that the jet plasma indeed contributed to the heating of the coronal loops, as the average temperature and EM at the middle of the coronal loops were higher than those before the plasma arrived, even after the plasma left.

\subsection{Multi-temperature Plasma in Coronal Loops}

\begin{figure*}[ht!]
    \centering
    \resizebox{\hsize}{!}{\includegraphics[width=0.8\linewidth]{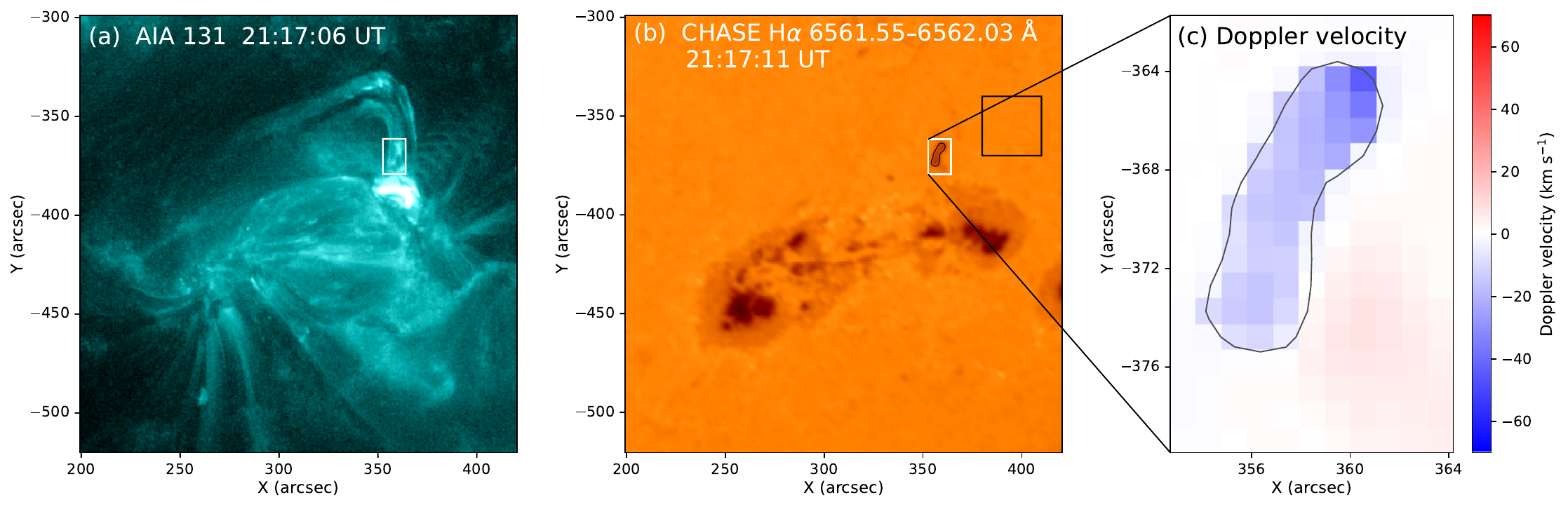}}
    \caption{CHASE $\mathrm{H\alpha}$ blue-wing images and Doppler velocity map. (a) SDO/AIA 131 $\mathrm{\text{\AA}}$ image at 21:17:06 UT. (b) Averaged emission from CHASE data over the wavelength range of 6561.55$\mathrm{\text{\AA}}$ to 6562.03$\mathrm{\text{\AA}}$, which corresponds to the blue wing of $\mathrm{H\alpha}$ at -1.25 $\mathrm{\text{\AA}}$ to -0.77 $\mathrm{\text{\AA}}$ from line center. The black box in panel b outlines the region used to calculate background intensity $I_0$ in the cloud model. The white boxes in panels a,b mark the plasma at different passbands. The black curve in panel b is the contour of counting rate equal to 800. (c) Doppler velocity map of the white-box region in panel b. The black contour corresponds to the black contour in panel b. Doppler velocities within the contour were derived from single-cloud-model fitting, whereas those outside the contour were calculated using the first moment.}
    \label{aia_chase_single_cloud_moment}
\end{figure*}

In addition to the hot plasma observed in AIA passbands (Fig. \ref{aia_fig}), the cool plasma was also detected in the coronal loops, as shown by the $\mathrm{H\alpha}$ observations (outlined by the black contour in Fig. \ref{aia_chase_single_cloud_moment}b). To reveal the kinematic state of cool plasma, we fitted the $\mathrm{H\alpha}$ spectra. Specifically, for the region with prominent $\mathrm{H\alpha}$ absorption (i.e., the region of cool plasma), the Doppler velocities were derived using the single-cloud model (Fig. \ref{aia_chase_single_cloud_moment}), which better reflects the physical process of spectrum formation \citep{Beckers1964,2014ApJ...792...13H,2024ApJ...961L..30Q}. In this model, the total intensity is given by 
\begin{equation}
\label{formula3}
    I=I_0 e^{-\tau} + S(1-e^{-\tau}),
\end{equation}
where $I_0$ is the background intensity and $S$ is the source function. The optical depth $\tau$ is given by
\begin{equation}
    \label{formula2}
    \tau(\lambda)=\tau_0\exp\left[-\frac{(\lambda-\lambda_0-\frac{v\lambda_0}{c})^2}{W^2}\right],
\end{equation}
where $\tau_0$ is the optical depth at the line center, $c$ is the velocity of light, $\lambda_0$ is the rest wavelength of the $\mathrm{H\alpha}$ line, $W$ is the line width, and $v$ is the Doppler velocity. Negative (positive) Doppler velocities indicate blueshifts (redshifts), meaning that the plasma is moving toward (away from) the observer. In addition, the velocities in the region outside the black contour were calculated from the first moment of the spectral profile.

The fitting results show that the cool plasma moved toward the observer at an average speed of $17\ \mathrm{km\ s^{-1}}$. This indicates that the flare/jet event can inject not only hot mass but also cool plasma into the coronal loops, the latter of which has also been reported in other coronal transient phenomena including those in loops \citep{2013ApJ...771...21W,2019ApJ...887...56T}. Furthermore, the ejected plasma in the H$\alpha$ passband and the ejected brightenings at 131 $\mathrm{\text{\AA}}$ are spatially consistent (Fig. \ref{aia_chase_single_cloud_moment}a,b). Therefore, the plasma injected into coronal loops is actually a multi-temperature mixture comprising both hot and cold components.

\subsection{Ejected Plasma in Source Region}

\begin{figure*}[ht!]
    \centering
    \resizebox{\hsize}{!}{\includegraphics{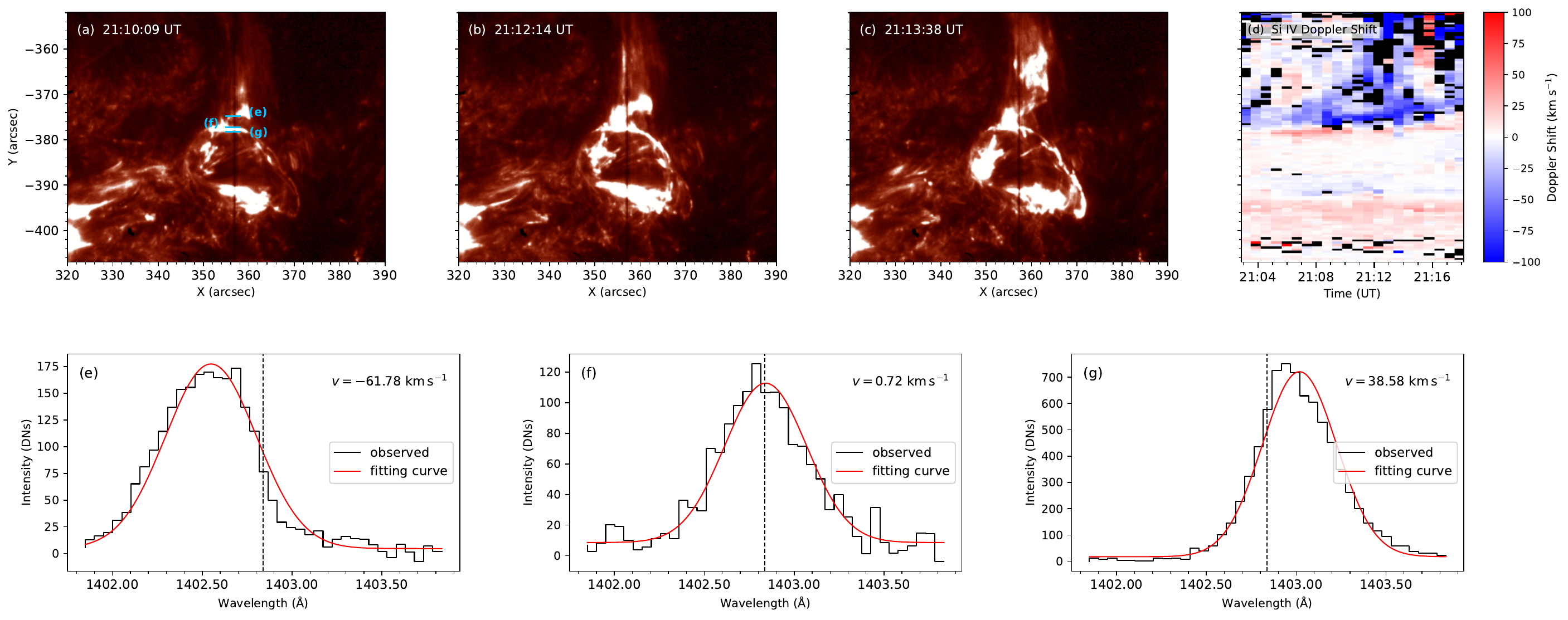}}
    \caption{IRIS observations of the flare/jet source region. (a)-(c) IRIS 1400 $\mathrm{\text{\AA}}$ slit-jaw images of the source region. The vertical black line indicates the slit position. The labels ``(e)''-``(g)'' in panel a mark the locations where the spectra shown in panels e-g are extracted. (d) Temporal evolution of the Doppler velocity along the slit. Black regions indicate location where the signal-to-noise ratio is too low for reliable fitting. Panels e-g show the corresponding $\mathrm{Si \ IV\ 1402.77\ \text{\AA}}$ spectra. The vertical black dashed line indicates the calibrated reference wavelength 1402.837 $\mathrm{\text{\AA}}$. The black curves represent the observed spectra, with the corresponding single-Gaussian fitting overplotted in red. The parameter $v$ denotes the Doppler velocities obtained from single-Gaussian fitting. To obtain more reliable Doppler velocity, the spectra of three adjacent points are summed to serve as the spectrum profile with a higher signal-to-noise ratio for fitting (for panels e-g).}
    \label{IRIS_fig}
\end{figure*}

To understand the origin of plasma injected into the coronal loops, we investigated plasma dynamics around the reconnection sites during the flare, using IRIS $\mathrm{Si\ IV\ 1400\ \text{\AA}}$ slit-jaw images and $\mathrm{Si\ IV\ 1402.77\ \text{\AA}}$ spectra (Fig. \ref{IRIS_fig}). The field of view of IRIS images covers the source region, with the slit passing right through the base of the fan-spine structure. We used the spectra of $\mathrm{O\ I\ 1355.599\ \text{\AA}}$ and $\mathrm{C\ I\ 1355.844\ \text{\AA}}$ to perform wavelength calibration and obtained a reference wavelength of $1402.837\ \text{\AA}$ for the $\mathrm{Si\ IV\ 1402.77\ \text{\AA}}$ line \citep{2018SoPh..293..149W}. The Doppler velocities were then calculated relative to this calibrated reference wavelength.

Fig. \ref{IRIS_fig}a–c clearly show that the plasma injected into the coronal loops originated near the null point of the fan-spine structure during the flare. The Doppler velocity exhibits a clear sign reversal across the null point (Fig. \ref{IRIS_fig}d). Specifically, the jet plasma above the null point is strongly blueshifted (Fig. \ref{IRIS_fig}e) while the plasma below the null point is redshifted (Fig. \ref{IRIS_fig}g), with the Doppler velocity near the point remaining close to zero (Fig. \ref{IRIS_fig}f). Such oppositely directed Doppler velocities are indicative of bidirectional reconnection outflows. The occurrence of magnetic reconnection is also indicated by a $\sim5\%$ decrease in the positive LOS magnetic flux below the fan surface during 21:14--21:18 UT (Fig. \ref{aia_fig}j), a signature of flux cancellation. The imaging and spectral results, together with the magnetic-flux evolution, indicate that magnetic reconnection occurred near the null point of fan-spine structure located at the loops' feet and generated bidirectional outflows, in which the upward outflow manifests as a jet and injects plasma upwards into the coronal loops. Such a scenario of reconnection driving plasma ejection is consistent with jet-like events in previous studies, which are also associated with magnetic flux cancellation \citep{2016ApJ...832L...7P,2018ApJ...853..189P,2018ApJ...868L..27P,2019ApJ...887L...8P,2021ApJ...921L..20P,2017ApJ...844...28S}.

\section{Summary and Discussions}
\label{sect4}
\begin{figure}
    \centering
    \includegraphics[width=0.6\linewidth]{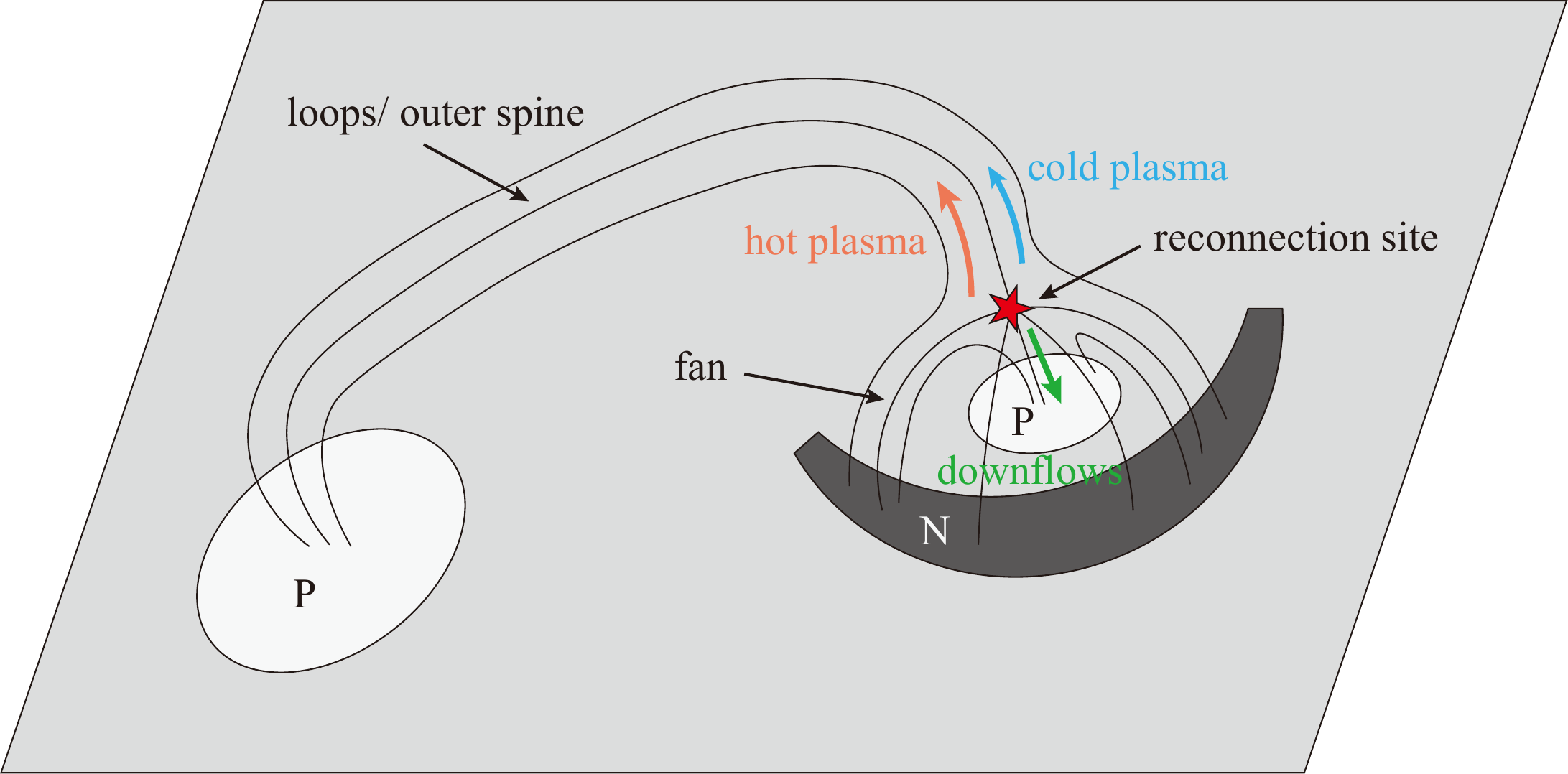}
    \caption{Schematic illustration of the magnetic configuration and physical process of the studied event. The white and black regions represent positive and negative polarities, respectively. The black curves depict the fan-spine structure, where the outer spine corresponds to the coronal loops and the base of fan-spine structure corresponds to the source region of flare/jet in observations. The star marks the null point of the fan-spine structure and also the magnetic reconnection taking place therein. The arrows in orange and blue represent the hot and cold plasma ejected by the reconnection into the coronal loops. The green arrow indicates the downward reconnection outflows to the solar surface.}
    \label{sketch}
\end{figure}

In this work, we studied a coronal-loop heating event originating from a flare/jet that occurred near the loops' foot via multi-wavelength observations. The magnetic configuration of this event exhibits a fan-spine structure, comprising a fan structure anchored around a parasitic positive polarity surrounded by negative polarity and an outer spine extending toward a remote positive polarity, as illustrated in Fig. \ref{sketch}. During the flare, magnetic reconnection occurred near the null point of the fan-spine structure, and a part of the plasma was injected from the reconnection sites into the coronal loops along the outer spine, while the other part was ejected downward to the solar surface. The plasma injected into the coronal loops exhibits a broad temperature distribution, with a fraction remaining relatively cool while others are substantially heated, reaching an average temperature of approximately 5 MK (Figs. \ref{DEM_fig}, \ref{aia_chase_single_cloud_moment}, and \ref{IRIS_fig}). Due to the plasma injection, the coronal loops along the outer spine are heated and exhibit enhanced emission during and even after the flare/jet event. These observations support the model that the magnetic reconnection occurring near the coronal loops' footpoint heats the loops through the injection of energy and mass. 

Our findings provide insights into magnetic reconnection in this scenario, particularly its observational signatures and magnetic configuration. The previous studies, although suggesting a link between coronal-loop heating and reconnection, did not provide sufficient evidence for the occurrence of magnetic reconnection or its specific configuration, mainly because reconnection takes place at an unresolved spatial scale \citep{2010ApJ...724.1083G,2014ApJ...795L..24T,2018A&A...615L...9C}. Here, thanks to the large scale of reconnecting structures, the reconnection near the loops' footpoints is convincingly evidenced by the reconnection outflows detected in both imaging and spectroscopy. The reconnection topology is found to be a fan-spine structure, as revealed by the distribution of photospheric magnetic fields and the emission structures in (E)UV bands. 

Our findings also illustrate in detail the thermodynamic evolution of coronal loops in the footpoint-reconnection model of coronal-loop heating. Specifically, the results clearly reveal the complete process that the plasma is heated and expelled by the reconnection and subsequently injected into the loops, which is rarely disclosed in other events in favor of this model \citep{2018ApJ...856..127G,2017ApJS..229....4C}. The observations also indicate that the jet plasma injected into the coronal loops consists of both hot and cold components. This result is therefore important for developing and constraining models of coronal-loop heating that involve such upward transport of energy and plasma \citep{2011A&A...532A.112Z,2020ApJ...891...52S}.

The scenario of magnetic reconnection heating coronal loops revealed here could be applicable to other coronal-loop heating events. On the one hand, although some studies have shown that coronal loops rooted in unipolar field do not necessarily require reconnection in the lower atmosphere for heating  \citep{2017ApJ...843L..20T,2021ApJ...908..151T,2025ApJ...987...98A}, the heating of many coronal loops rooted in mixed-polarity regions has been associated with magnetic reconnection near their feet \citep{2019ApJ...873...75S,2020A&A...644A.130C}. Notably, the photospheric magnetic field distribution near the footpoints of the latter loops, albeit on smaller scales, exhibits a pattern of opposite-polarity magnetic elements embedded in predominantly unipolar regions, similar to that observed in the event studied here \citep{2014ApJ...795L..24T,2017ApJS..229....4C}. This suggests that coronal-loop heating events with footpoints in mixed polarities, even when driven by smaller-scale reconnection processes, may also exhibit a fan-spine reconnection configuration as revealed here. However, for coronal loops rooted in unipolar field, the configuration of the reconnection that occurs near their footpoints and heats them still requires further investigation \cite[e.g.,][]{2026arXiv261036362T}. On the other hand, the results also suggest that magnetic reconnection near the coronal loops' feet can inject plasma and transfer energy into the loops. This might also hold even when magnetic reconnection occurs in a lower-atmosphere layer at coronal-loop footpoints, which is motivated by that hot plasma generated by energy release in such layers can still be transported upward into the corona \citep{2010ApJ...724.1083G,2018MNRAS.479.2382L}. However, strong radiative losses in the lower atmosphere can also limit upward energy transport. In consequence, the extent to which magnetic reconnection occurring at lower layers contributes to coronal-loop heating remains an open question. Taken together, although our findings stem from a single coronal-loop heating event involving relatively large-scale magnetic reconnection process, the scenario revealed here—characterized mainly by the reconnection configuration and the transport of energy and mass—offers a potential framework for understanding more general coronal-loop heating events driven by magnetic reconnection, whether on smaller scales or in the lower atmosphere.

\begin{acknowledgments}

The work of J.H. S., C. X., X. C. and M.D. D. was supported by the NSFC under grants 12403066 and 12525305, the Jiangsu NSF under grant BK20241187, the Fundamental Research Funds for the Central Universities (KG202506), and the Jiangsu Funding Program for Excellent Postdoctoral Talent.
Solar Dynamics Observatory (SDO) is a mission of NASA’s Living With a Star Program.
IRIS is a NASA small explorer mission developed and operated by LMSAL with mission operations executed at NASA Ames Research Center and major contributions to downlink communications funded by ESA and the Norwegian Space Centre.
The CHASE mission is supported by the China National Space Administration (CNSA).

ChatGPT (OpenAI) was used during the preparation of this manuscript to assist with language refinement, to identify potentially relevant literature, and to provide coding assistance. The authors independently verified the relevance and accuracy of the suggested references and reviewed the AI-assisted manuscript text and code. Responsibility for the final manuscript, analysis, and results lies entirely with the authors.

\end{acknowledgments}

\bibliography{sample701}{}
\bibliographystyle{aasjournalv7}

\end{document}